\documentclass[a4paper,10pt,twocolumn]{article}
\usepackage[textwidth=504pt,textheight=730pt,columnsep=14pt]{geometry}
\usepackage{amsmath,amssymb,bm}
\usepackage{graphicx}
\usepackage{microtype}
\usepackage[superscript]{cite}
\usepackage{url}
\usepackage[font=footnotesize,labelfont=bf,labelsep=period]{caption}
\usepackage[hidelinks]{hyperref}
\title{Improved Extrapolation of Critical Exponents in Nonequilibrium Relaxation Analysis}
\author{Yusuke Terasawa and Yukiyasu Ozeki\\[4pt]
  \small\itshape Department of Engineering Science, Graduate School of Informatics and Engineering,\\
  \small\itshape The University of Electro-Communications, Chofu, Tokyo 182-8585, Japan}
\date{}

\begin{document}
\twocolumn[
\begin{@twocolumnfalse}
\maketitle
\begin{abstract}
To improve the accuracy and precision of critical exponent estimates, we propose two modifications to the analysis of nonequilibrium relaxation of fluctuations.
First, assuming power-law decay of finite-time corrections, we evaluate local exponents at geometrically spaced times to construct sequences suitable for convergence acceleration by the Shanks transformation.
Second, following an earlier dynamical scaling study, we replace Gaussian process regression (GPR) with a neural network.
This enables us to fit relaxation data at all times in the analysis interval, including those previously omitted owing to computational constraints.
We applied the method to the two-dimensional Ising model and the two-dimensional Ashkin--Teller model at the Fateev--Zamolodchikov point.
In both models, geometric spacing reduced the deviations of the GPR estimates of the static critical exponents $\beta$, $\gamma$, and $\nu$ from their exact values to within statistical errors.
With the same geometrically spaced times for extrapolation, the neural network yielded smaller statistical errors than GPR for all three exponents in both models.
\end{abstract}
\end{@twocolumnfalse}
\vspace{1em}
]

\AddToHook{env/tabular/begin}{\footnotesize}
\AddToHook{env/thebibliography/begin}{\small}

\section{Introduction}
Critical phenomena are a central subject of research in many fields of physics.
Equilibrium Monte Carlo simulation is one of the standard methods for studying critical phenomena in spin systems.
In some systems, however, the time required to reach equilibrium is prohibitively long.
The nonequilibrium relaxation (NER) method\cite{Ozeki2007} addresses this problem by analyzing the time evolution of a system from a prescribed initial state.
Since the method requires no equilibration, it is particularly useful for systems that are difficult to equilibrate.
First-order transitions can be analyzed by mixed-phase initialization, in which the ordered and disordered phases each occupy half of the system initially.\cite{Ozeki2003_mpi,Rebbi1980,Fucito1982}
Scaling analyses based on specific functional forms of the relaxation time have also been applied to Kosterlitz--Thouless transitions,\cite{Ozeki2003,Echinaka2016} spin-glass transitions,\cite{Yamamoto2004,Nakamura2016,Nakamura2019,Terasawa2023} and explosive percolation.\cite{Hagiwara2022}

In the NER method, observables are measured at each time step, so that even a single relaxation history provides many data points.
Moreover, many independent samples are generated to improve the statistical precision.
Making full use of the resulting large dataset thus requires careful consideration of both data handling and computational cost.

Scaling analysis in the NER method is also referred to as dynamical scaling.
The estimation of scaling parameters in finite-size scaling analysis has been improved by Gaussian process regression (GPR)\cite{Harada2011} and deep learning.\cite{Yoneda2023}
Similar improvements have been made in dynamical scaling analysis using GPR\cite{Echinaka2016} and deep learning.\cite{Terasawa2026}
For $N$ data points, the use of a neural network (NN) in the latter study reduced the computational cost of parameter optimization from $O(N^3)$ for GPR to $O(N)$.
This reduction enabled the use of the entire dataset, which had to be thinned for GPR, and led to more precise estimates.

The analysis of the relaxation of fluctuations provides a means of estimating critical exponents precisely from NER data by taking finite-time corrections into account.\cite{Ozeki2007}
The estimates are based on the asymptotic behavior of quantities defined in terms of fluctuations of observables.
For example, the susceptibility is expected to behave as $\chi(t)\sim t^{\gamma/(z\nu)}$ at the transition temperature.
Estimating critical exponents from such quantities requires the slopes of their log--log plots against time.
Conventionally, these slopes were obtained by numerical differentiation of discrete simulation data.
Numerical differentiation amplifies statistical fluctuations in the observables and can lead to unstable estimates of the local exponents.
Osada and Ozeki\cite{Osada2024} proposed using GPR to evaluate the derivatives systematically and accurately.
Although this procedure improved the reliability of the analysis, the $O(N^3)$ cost of parameter optimization limits the amount of data that can be used.
As in dynamical scaling analysis,\cite{Terasawa2026} we expect to improve the precision by using an NN with an optimization cost of $O(N)$ to analyze all the data.

To account for finite-time corrections, one usually extrapolates the critical exponents evaluated at finite times $t$ to the limit $t\to\infty$.
For systematic extrapolation, Osada and Ozeki\cite{Osada2024} proposed using the Shanks transformation\cite{Shanks1955} to accelerate the convergence of sequences of finite-time estimates.
They employed the $\epsilon$-algorithm,\cite{Wynn1956,Sidi2003,Brezinski2020} an efficient implementation of this transformation.
This method yielded particularly precise estimates of the critical exponents of the two-dimensional (2D) Ising model.
To clarify its range of applicability, we tested a similar procedure on other exactly solvable models.
We found that in some cases it failed to reproduce the exact values with sufficient accuracy.

To address this problem, we focus on how to construct the sequences to which the Shanks transformation is applied.
A typical sequence for which the transformation is effective has the form
\begin{equation}
    \label{eq:exponential_convergence}
    v_s=V+a\lambda^s+\cdots,\qquad 0<|\lambda|<1,
\end{equation}
where $v_s$ is the term with index $s$, $V$ is the limit of the sequence, and $a$ and $\lambda$ are constants.
Thus, the transformation is effective when the deviation from the limit decreases exponentially with the sequence index $s$.
In the previous study, the authors compared the critical exponents evaluated at time $t$ with the exact values for the 2D Ising model and assumed that the deviations decay exponentially with $t$.
Under this assumption, evaluating the critical exponents at linearly spaced times gives sequences suitable for the Shanks transformation.
In the present study, we assume that the deviations decay as $t^{-\omega}$.
The resulting sequence converges exponentially if the evaluation times form a geometric progression, $t_s=t_0r^s$ with $r>1$.
Since power-law corrections are common in phase transitions and critical phenomena, we expect this choice of times to be effective for a wide variety of systems.

In this study, we examine the effectiveness of extrapolation using geometrically spaced times and of NN regression using the full dataset.
We test both procedures on solvable models whose critical exponents are known exactly.
The starting time of the analysis has conventionally been chosen empirically.
We introduce an explicit criterion for selecting this time to exclude the effects of the initial relaxation.
By specifying these procedures, we aim to establish a method applicable to a wide variety of models.

The remainder of this paper is organized as follows.
In Sect.~\ref{sec:method}, we describe how critical exponents are estimated from the relaxation of fluctuations.
We explain how we fit the relaxation data by GPR and an NN and how we construct and extrapolate the sequences of critical exponents.
In Sect.~\ref{sec:results}, we apply the method to the 2D Ising model and the 2D Ashkin--Teller model at the Fateev--Zamolodchikov point.
For both models, we compare the extrapolated values obtained with geometrically and linearly spaced times.
We then compare the precision of the critical exponent estimates obtained by the two regression methods using geometrically spaced times for extrapolation.
Finally, we summarize the results and discuss remaining problems in Sect.~\ref{sec:summary}.

\section{Method}
\label{sec:method}
\subsection{Nonequilibrium relaxation of fluctuations}
\label{sec:fluctuation_relaxation_analysis}
We first describe how to estimate $\beta$, $\gamma$, $\nu$, and $z$ from NER data.
In NER analysis, finite-size effects must be negligible throughout the simulation.
We start from a state in which all spins are aligned.
Let $t$ denote the elapsed time in Monte Carlo steps (MCSs) and $m(t)$ the magnetization at time $t$.
At the critical point, the magnetization is expected to obey the asymptotic power law
\begin{equation}
    \label{eq:asymptotic_behavior_m}
    m(t) \sim t^{-\beta/(z\nu)}.
\end{equation}
It is convenient to define the local exponent $\lambda_m(t)$ by
\begin{equation}
    \label{eq:local_exponent_m}
    \lambda_{m}(t) = -\frac{\partial \log m(t)}{\partial \log t} \to \frac{\beta}{z\nu}.
\end{equation}
This quantity is expected to approach $\beta/(z\nu)$ at sufficiently large $t$.
The quantities defined by fluctuations are also expected to diverge algebraically at long times as
\begin{equation}
    \label{eq:asymptotic_behavior_chi}
    \chi(t) = \langle m(t)^2 \rangle - \langle m(t) \rangle^2 \sim t^{\gamma/(z\nu)},
\end{equation}
\begin{equation}
    \label{eq:asymptotic_behavior_delm}
    \partial m(t) = |\langle m(t)e(t)\rangle - \langle m(t) \rangle \langle e(t) \rangle| \sim t^{(1-\beta)/(z\nu)},
\end{equation}
where $e(t)$ is the energy per site at time $t$.
We similarly define the corresponding local exponents by
\begin{equation}
    \label{eq:local_exponent_chi}
    \lambda_{\chi}(t) = \frac{\partial \log \chi(t)}{\partial \log t} \to \frac{\gamma}{z\nu},
\end{equation}
\begin{equation}
    \label{eq:local_exponent_delm}
    \lambda_{\partial m}(t) = \frac{\partial \log \partial m(t)}{\partial \log t} \to \frac{1-\beta}{z\nu}.
\end{equation}
Using Eqs.~(\ref{eq:local_exponent_m}), (\ref{eq:local_exponent_chi}), and (\ref{eq:local_exponent_delm}) and the hyperscaling relation $2\beta+\gamma=d\nu$, we define $\beta(t)$, $\gamma(t)$, $\nu(t)$, and $z(t)$ in terms of the local exponents at finite times.
The critical exponents are given by their respective limits as $t\to\infty$,
\begin{equation}
    \label{eq:critical_exponents_from_local_exponents}
    \begin{aligned}
        \beta &= \lim_{t\to\infty}\beta(t)
        = \lim_{t\to\infty}\frac{\lambda_m(t)}
             {\lambda_{\partial m}(t)+\lambda_m(t)}, \\
        \gamma &= \lim_{t\to\infty}\gamma(t)
        = \lim_{t\to\infty}\frac{\lambda_\chi(t)}
             {\lambda_{\partial m}(t)+\lambda_m(t)}, \\
        \nu &= \lim_{t\to\infty}\nu(t)
        = \lim_{t\to\infty}\frac{2\lambda_m(t)+\lambda_\chi(t)}
             {d\bigl(\lambda_{\partial m}(t)+\lambda_m(t)\bigr)}, \\
        z &= \lim_{t\to\infty}z(t)
        = \lim_{t\to\infty}\frac{1}
             {\nu(t)\bigl(\lambda_{\partial m}(t)+\lambda_m(t)\bigr)}.
    \end{aligned}
\end{equation}
Here, $d$ is the spatial dimension.
To estimate the critical exponents from NER data, we first obtain $m(t)$, $\chi(t)$, and $\partial m(t)$ by simulation.
We then calculate the local exponents $\lambda_m(t)$, $\lambda_\chi(t)$, and $\lambda_{\partial m}(t)$ from the derivatives of the logarithms of these quantities with respect to $\log t$.
Finally, we obtain the critical exponents by extrapolating the finite-time estimates derived from the local exponents to $t\to\infty$.

Equations~(\ref{eq:asymptotic_behavior_m}), (\ref{eq:asymptotic_behavior_chi}), and (\ref{eq:asymptotic_behavior_delm}) hold in the asymptotic regime after the initial relaxation.
Including the initial relaxation in the regression may therefore affect the estimation of the asymptotic behavior.
To exclude the initial relaxation systematically, we determine the starting time of the analysis by fitting two straight lines to the data on a log--log scale.
At the critical point, an observable asymptotically obeys a power law.
Its log--log plot thus approaches a straight line as time increases, even in the presence of finite-time corrections.
During the initial relaxation, the observable generally deviates from this behavior and gradually approaches the asymptotic power law.
To locate this change in behavior, we divide the data at a given time and fit a straight line to each part.
The fit to the initial relaxation serves only to determine the starting time of the analysis and does not imply a power law in this regime.
Both lines can be obtained by linear least squares, which is computationally simpler than performing GPR or NN regression for each candidate splitting time.

For each observable $q=m,\chi,\partial m$, we independently fit straight lines to the log--log data for $t_i<\tau$ and $t_i\geq\tau$ and evaluate the residual sum of squares
\begin{equation}
    \label{eq:initial_relaxation_residual}
    \begin{aligned}
        R_q(\tau)
        &= \min_{a_-,b_-}
           \sum_{t_i<\tau}
           \left[\log q(t_i)-a_--b_-\log t_i\right]^2 \\
        &\quad + \min_{a_+,b_+}
           \sum_{t_i\geq\tau}
           \left[\log q(t_i)-a_+-b_+\log t_i\right]^2.
    \end{aligned}
\end{equation}
We take the time that minimizes $R_q(\tau)$ over the search interval as the boundary between the initial relaxation and the asymptotic power-law regime,
\begin{equation}
    \label{eq:initial_relaxation_split}
    \tau_q = \underset{\tau}{\operatorname{arg\,min}}\, R_q(\tau).
\end{equation}
To exclude the initial relaxation of all three observables, we set the common starting time to
\begin{equation}
    \label{eq:initial_relaxation_cutoff}
    t_{\mathrm{min}}=\max\{\tau_m,\tau_{\chi},\tau_{\partial m}\},
\end{equation}
and use the data for $t\geq t_{\mathrm{min}}$ in the regression.

\subsection{Gaussian process regression}
\label{sec:gaussian_process_regression}
To evaluate the local exponents, we need the derivatives of the logarithms of the observables with respect to $\log t$.
Following Ref.~\citen{Osada2024}, we use GPR to fit a smooth function to the relaxation data and differentiate it analytically to obtain the local exponents.
We denote the quantity to be fitted by $q(t)$, which is one of $1/m(t)$, $\chi(t)$, and $\partial m(t)$, and write the data at time $t_i$ as $(t_i,q_i)$ with $q_i=q(t_i)$.

To stabilize the regression, we use the same transformation of variables for GPR and for the NN regression described in the next subsection.
Let $e_{q_i}$ be the standard error of $q_i$.
We define the transformed time $X_i$, the transformed observable $Y_{i,q}$, and its standard error $E_{i,q}$ by
\begin{equation}
    \label{eq:gpr_data_transformation}
    \begin{aligned}
        X_i &= \frac{1}{\log t_i+c_x}, \\
        Y_{i,q} &= \frac{1}{c_{q1}\log q_i+c_{q2}}, \\
        E_{i,q} &= \frac{c_{q1}e_{q_i}}{q_i(c_{q1}\log q_i+c_{q2})^2}, \\
        c_x &= 1-\min_i\{\log t_i\}, \\
        c_{q1} &= \frac{\max_i\{\log t_i\}-\min_i\{\log t_i\}}
                        {\max_i\{\log q_i\}-\min_i\{\log q_i\}}, \\
        c_{q2} &= 1-c_{q1}\min_i\{\log q_i\}.
    \end{aligned}
\end{equation}
Here, $E_{i,q}$ is obtained by error propagation.
We determine $c_x$, common to the three observables, and $c_{q1}$ and $c_{q2}$, specific to each observable, from the finite-time data used in the regression.
This transformation gives $0<X_i,Y_{i,q}\leq 1$.
Owing to the computational cost of GPR, we select data at 100 logarithmically spaced times between the minimum and maximum times in the dataset, $t_{\mathrm{min}}$ and $t_{\mathrm{max}}$.
We assume that $q(t)\to\infty$ as $t\to\infty$ for all three observables at the critical point in the thermodynamic limit.
We therefore add the point $(X_i,Y_{i,q},E_{i,q})=(0,0,0)$ to each dataset.

We perform GPR separately for each observable $q$.
The elements of the covariance matrix $\Sigma(\boldsymbol{\theta})$ are given by
\begin{equation}
    \label{eq:gpr_covariance}
    \Sigma_{ij}(\boldsymbol{\theta})
    =E_{i,q}^2\delta_{ij}+K(X_i,X_j;\boldsymbol{\theta}),
\end{equation}
where $\delta_{ij}$ is the Kronecker delta.
As in the previous study, we use the sum of a Gaussian kernel and a constant kernel,
\begin{equation}
    \label{eq:gpr_kernel}
    K(X_i,X_j;\boldsymbol{\theta})
    =\theta_1^2\exp\left[-\frac{(X_i-X_j)^2}{2\theta_2^2}\right]+\theta_3^2.
\end{equation}
We determine the hyperparameters $\boldsymbol{\theta}=(\theta_1,\theta_2,\theta_3)$ by maximizing the log-likelihood
\begin{equation}
    \label{eq:gpr_log_likelihood}
    \begin{aligned}
        \log L(\boldsymbol{\theta})
        &=-\frac{1}{2}\log|\Sigma(\boldsymbol{\theta})|
         -\frac{1}{2}\boldsymbol{Y}^{\mathsf T}\Sigma(\boldsymbol{\theta})^{-1}\boldsymbol{Y} \\
        &\quad -\frac{N_{\mathrm{GPR}}}{2}\log(2\pi).
    \end{aligned}
\end{equation}
Here, $\boldsymbol{Y}=(Y_{i,q})_i$ and $N_{\mathrm{GPR}}$ is the total number of data points used in the regression, including the additional point $(X_i,Y_{i,q},E_{i,q})=(0,0,0)$.

With the optimized hyperparameters $\boldsymbol{\theta}_{\mathrm{opt}}$, the regression function and its derivative are given by
\begin{equation}
    \label{eq:gpr_prediction_and_derivative}
    \begin{aligned}
        Y_{\mathrm{predict}}(X)
        &=\boldsymbol{k}(X)^{\mathsf T}\Sigma(\boldsymbol{\theta}_{\mathrm{opt}})^{-1}\boldsymbol{Y}, \\
        \frac{dY_{\mathrm{predict}}(X)}{dX}
        &=\left(\frac{d\boldsymbol{k}(X)}{dX}\right)^{\mathsf T}
          \Sigma(\boldsymbol{\theta}_{\mathrm{opt}})^{-1}\boldsymbol{Y},
    \end{aligned}
\end{equation}
where the $i$th component of $\boldsymbol{k}(X)$ is $K(X_i,X;\boldsymbol{\theta}_{\mathrm{opt}})$.
Using the transformation in Eq.~(\ref{eq:gpr_data_transformation}), we obtain the local exponent from the regression function as
\begin{equation}
    \label{eq:local_exponent_from_gpr}
    \begin{gathered}
    \frac{d\log q(t)}{d\log t}
    =\frac{X^2}{c_{q1}Y_{\mathrm{predict}}(X)^2}
     \frac{dY_{\mathrm{predict}}(X)}{dX},
    \\ X=\frac{1}{\log t+c_x}.
    \end{gathered}
\end{equation}
For $q=1/m,\chi,\partial m$, this expression gives $\lambda_m$, $\lambda_\chi$, and $\lambda_{\partial m}$, respectively, as defined in the preceding subsection.
We can thus evaluate the local exponents at any time in the analysis interval.

\subsection{Neural network regression}
\label{sec:rbf_regression}
To evaluate the local exponents using relaxation data at every integer time in the analysis interval, we employ a radial basis function (RBF) neural network.\cite{Moody1989,Hastie2009}
With the transformed time $X$ defined in Eq.~(\ref{eq:gpr_data_transformation}) as the input, we express the regression function for observable $q$ as
\begin{equation}
    \label{eq:rbf_regression}
    \widehat Y_q(X)=\sum_{j=1}^{H}w_{qj}\phi_{qj}(X),
\end{equation}
where $H$ is the number of units in the hidden layer and $w_{qj}$ is the output weight of unit $j$ for observable $q$.
We define the basis functions by
\begin{equation}
    \label{eq:rbf_basis}
    \phi_{qj}(X)=\exp\left[-\frac{(X-c_j)^2}{2\ell_q^2}\right]
                -\exp\left[-\frac{c_j^2}{2\ell_q^2}\right].
\end{equation}
The number of units $H$ and the centers $c_j$ are common to the three observables, whereas we assign one width $\ell_q$ to each observable.
Since $\phi_{qj}(0)=0$ in Eq.~(\ref{eq:rbf_basis}), the regression function satisfies the condition $\widehat Y_q(0)=0$ corresponding to the long-time limit, irrespective of the output weights.

In RBF networks, the centers $c_j$ are often determined by $k$-means clustering.\cite{Moody1989,Hastie2009}
To take account of the statistical errors of the observables at each time, we use one-dimensional weighted $k$-means clustering.
We assign the weight $u_i=\sum_q E_{i,q}^{-2}$ to time $t_i$ and divide all integer times in the analysis interval into $H$ groups $G_1,\ldots,G_H$.
We seek the partition that minimizes the weighted within-group sum of squares
\begin{equation}
    D=\sum_{j=1}^{H}\sum_{i\in G_j}u_i(X_i-c_j)^2,\qquad
    c_j=\frac{\sum_{i\in G_j}u_i X_i}{\sum_{i\in G_j}u_i}.
\end{equation}
For this partition, we take the weighted mean $c_j$ of each group as the center of the corresponding basis function.

With the centers $c_j$ fixed, we determine the width $\ell_q$ and output weights $w_{qj}$ for each observable by minimizing the weighted mean squared error (MSE)
\begin{equation}
    \label{eq:rbf_mse}
    L_q=\frac{1}{N_t}\sum_{i=1}^{N_t}
    \frac{\bigl[Y_{i,q}-\widehat Y_q(X_i)\bigr]^2}{E_{i,q}^{\,2}}
\end{equation}
over all $N_t$ integer times in the analysis interval.

We next describe how we select $H$.
In the NER method, the volume of data would be very large if we stored the relaxation history of every sample separately.
We therefore repeat the simulation independently under the same conditions.
For each run, we sum the quantities needed to calculate the observables over the $n$ samples at each time and store the sums.
The sums up to the final time $t_{\mathrm{max}}$ in a single run constitute one block.
The data for all $N_{\mathrm{sample}}$ samples thus consist of $N_{\mathrm{sample}}/n$ blocks.
We select $H$ by fivefold cross-validation using these blocks.
We divide the blocks into five groups and use each group in turn for validation and the remaining four for training.
For each candidate $H=1,\ldots,20$, we determine the centers, widths, and output weights from the training data.
Let $L_{fq}(H)$ be the value of Eq.~(\ref{eq:rbf_mse}) evaluated on the validation data in fold $f$.
We average this loss over the three observables to obtain $L_f(H)=\frac{1}{3}\sum_q L_{fq}(H)$.

We use the one-standard-error rule to make the final choice of $H$.
We first calculate the mean validation loss over the five folds, $\overline L(H)=\frac{1}{5}\sum_{f=1}^{5}L_f(H)$, and denote the number of units that minimizes it by $H_*$.
We obtain the standard error $\mathrm{SE}_*$ of $\overline L(H_*)$ by dividing the sample standard deviation of the five values $L_f(H_*)$ by $\sqrt{5}$.
We then select the smallest $H$ satisfying
\begin{equation}
    \overline L(H)\leq\overline L(H_*)+\mathrm{SE}_*.
\end{equation}

With $H$ fixed at the selected value, we fit the original sample consisting of all the blocks and each bootstrap sample separately.
We analytically differentiate the resulting $\widehat Y_q(X)$ with respect to $X$ and substitute the regression function and its derivative into Eq.~(\ref{eq:local_exponent_from_gpr}) to obtain the local exponent for each observable.

\subsection{Extrapolation by the Shanks transformation}
\label{sec:epsilon_extrapolation}
We now describe how we estimate the limits as $t\to\infty$ in Eq.~(\ref{eq:critical_exponents_from_local_exponents}).
For extrapolation, we use the Shanks transformation\cite{Shanks1955} and its efficient implementation, the $\epsilon$-algorithm.\cite{Wynn1956,Sidi2003,Brezinski2020}
This method is suitable for accelerating the convergence of sequences that approach their limit $V$ exponentially, as in Eq.~(\ref{eq:exponential_convergence}).
Since the convergence of the sequence depends on the choice of evaluation times, we consider both geometrically and linearly spaced times.

Let $v(t)$ denote any one of $\beta(t)$, $\gamma(t)$, $\nu(t)$, and $z(t)$.
We evaluate $v(t)$ from the regression results at times $t_s$ to construct the sequence $v_s=v(t_s)$.
We define the two sets of evaluation times by
\begin{equation}
    \label{eq:sequence_for_extrapolation}
    \begin{aligned}
        t_s^{\mathrm{lin}}
        &=t_{\mathrm{min}}+\frac{s}{N-1}(t_{\mathrm{max}}-t_{\mathrm{min}}),\\
        t_s^{\mathrm{geo}}
        &=t_{\mathrm{min}}\left(\frac{t_{\mathrm{max}}}{t_{\mathrm{min}}}\right)^{s/(N-1)}, \\
        s&=0,\ldots,N-1.
    \end{aligned}
\end{equation}
Here, $t_{\mathrm{min}}$ and $t_{\mathrm{max}}$ are the lower and upper limits of the analysis interval, respectively.
We use $N=1003$ for both sequences.

We apply the same $\epsilon$-algorithm to the sequences $v_s$ constructed with the two sets of times.
The transformation is given by
\begin{equation}
    \label{eq:epsilon_algorithm}
    \begin{aligned}
    &\frac{1}{\epsilon_{s-1,k+1}-\epsilon_{s,k}}
    +\frac{1}{\epsilon_{s+1,k-1}-\epsilon_{s,k}} \\
    &\quad =\frac{1}{\epsilon_{s-1,k}-\epsilon_{s,k}}
    +\frac{1}{\epsilon_{s+1,k}-\epsilon_{s,k}}.
    \end{aligned}
\end{equation}
The initial conditions are $\epsilon_{s,-1}=\infty$ and $\epsilon_{s,0}=v_s$.
At each step, we perform the transformation over the range of indices for which all the required terms are available.

Following Ref.~\citen{Osada2024}, we take the last term of the sequence at each transformation order $k$, $v_{k,\mathrm{final}}=\epsilon_{N-1-2k,k}$, and use the median
\begin{equation}
    \label{eq:extrapolated_value_from_epsilon_algorithm}
    \widehat V=\mathrm{median}\left\{
        v_{k,\mathrm{final}}\,\middle|\,
        k=0,\ldots,\left\lfloor\frac{N-1}{2}\right\rfloor
    \right\}
\end{equation}
as our estimate of $V=\lim_{t\to\infty}v(t)$.
We use the median to reduce the effect of outliers arising from numerical errors.
We apply this procedure to the sequences for $\beta(t)$, $\gamma(t)$, $\nu(t)$, and $z(t)$.

To see why we choose geometrically spaced times, consider a power-law correction to the limiting value of $v(t)$.
Suppose that $v(t)$ has the asymptotic form
\begin{equation}
    \label{eq:power_law_correction}
    v(t)=V+A t^{-\omega}+\cdots,\qquad \omega>0.
\end{equation}
Evaluating $v(t)$ at geometrically spaced times $t_s=t_{\mathrm{min}}r^s$ with $r>1$, we obtain
\begin{equation}
    \label{eq:geometric_sequence_correction}
    v_s=V+A t_{\mathrm{min}}^{-\omega}(r^{-\omega})^s+\cdots
       =V+a\lambda^s+\cdots.
\end{equation}
Here, $a=A t_{\mathrm{min}}^{-\omega}$ and $\lambda=r^{-\omega}$.
Since $0<\lambda<1$, Eq.~(\ref{eq:geometric_sequence_correction}) has the form of Eq.~(\ref{eq:exponential_convergence}).
Thus, a correction that decays as a power of $t$ becomes exponential in $s$ when evaluated at geometrically spaced times, giving a sequence suitable for the Shanks transformation.
For this reason, we consider geometrically spaced times in addition to the linearly spaced times used in the previous study.
In practice, however, the sequences contain both statistical and numerical errors and need not exhibit this exponential convergence.
We compare the estimates obtained with the two sets of times to examine the effect of the time spacing.

Finally, we estimate the statistical errors of the critical exponents by the bootstrap method.\cite{Efron1979}
In the usual bootstrap method, the sampling distribution of an estimator is approximated by drawing samples of the original size with replacement from a set of independent and identically distributed observations.
In the NER method, the relaxation histories of individual samples generated independently under the same conditions can serve as the units of resampling.
As described in Sect.~\ref{sec:rbf_regression}, however, the volume of data is very large if all the relaxation histories are stored individually.
We therefore resample the $N_{\mathrm{sample}}/n$ blocks in which the data are stored.
To generate one bootstrap sample, we make $N_{\mathrm{sample}}/n$ draws with replacement from these $N_{\mathrm{sample}}/n$ blocks, assigning equal probability to each block.
At each time, we add the sums stored in the selected blocks and calculate the observables from the resulting totals.
For each bootstrap sample, we follow the same procedure as for the original sample, from regression to the estimation of the critical exponents.
We take the standard deviation ($1\sigma$) of the resulting estimates of each exponent as its statistical error.
The starting time determined from the original sample is kept fixed for all bootstrap samples.

\section{Results}
\label{sec:results}

\subsection{2D Ising model}
\label{sec:ising_results}
We first apply our method to the ferromagnetic Ising model on a square lattice.
The Hamiltonian is given by
\begin{equation}
    \label{eq:ising_hamiltonian}
    H=-J\sum_{\langle i,j\rangle}\sigma_i\sigma_j,
    \qquad \sigma_i=\pm1,\quad J>0,
\end{equation}
where the sum runs over nearest-neighbor pairs of sites.
In units of $J/k_{\mathrm B}$, the exact critical temperature is $T_{\mathrm c}=2/\log(1+\sqrt{2})=2.26918531\ldots$.
The exact static critical exponents are $\beta=1/8$, $\gamma=7/4$, and $\nu=1$.

Starting from the state with all spins aligned, $\sigma_i=+1$, we simulated the relaxation at the critical temperature using the Metropolis algorithm with skewed periodic boundary conditions.
The system size was $L=2001$, corresponding to $N=L(L-1)=4\,002\,000$ spins.
We defined the magnetization as $m(t)=N^{-1}\sum_i\sigma_i(t)$ and calculated $\chi(t)$ and $\partial m(t)$ from the magnetization and the energy per site.
We used a total of $1\,600\,000$ samples and analyzed the relaxation up to $2\times10^4$ MCSs.
A previous study\cite{Terasawa2026} showed that the size dependence of the magnetization relaxation is negligible up to $10^5$ MCSs for $L\geq1001$.
Since we used a larger lattice with $L=2001$ and restricted the analysis to the first $2\times10^4$ MCSs, we consider finite-size effects to be negligible.

We excluded the initial relaxation as described in Sect.~\ref{sec:fluctuation_relaxation_analysis}.
The starting times obtained for $m$, $\chi$, and $\partial m$ were 20, 15, and 19 MCSs, respectively.
Taking the largest of these values, we chose $20\leq t\leq2\times10^4$ MCSs as the common analysis interval for the three observables.

\begin{figure}[htbp]
    \centering
    \includegraphics[width=\columnwidth]{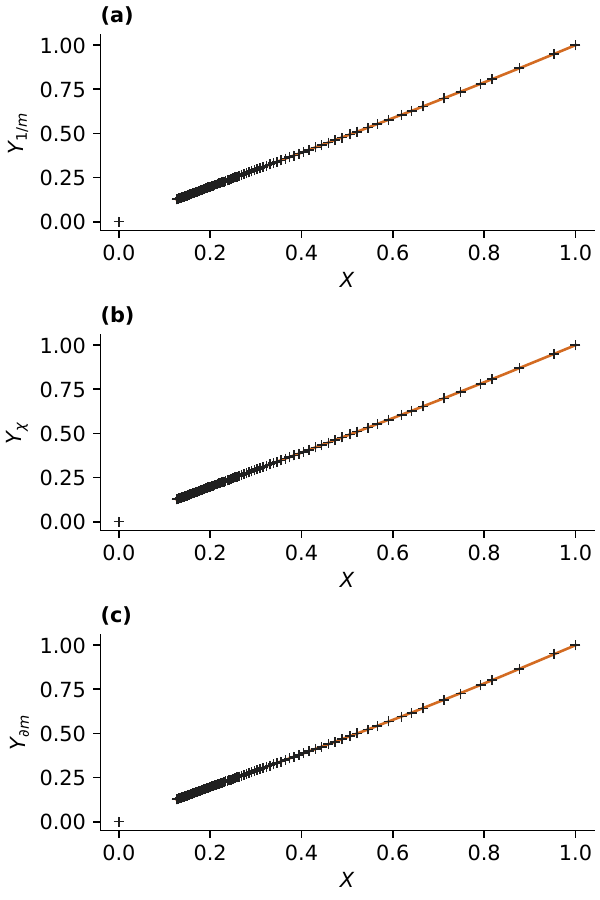}
    \caption{(Color online) GPR fits for the 2D Ising model. Panels (a), (b), and (c) show $1/m$, $\chi$, and $\partial m$, respectively, in the coordinates defined in Eq.~(\ref{eq:gpr_data_transformation}). The plus signs indicate the data used in the regression, and the solid lines show the fits over the analysis interval.}
    \label{fig:ising_regression}
\end{figure}

\begin{figure}[htbp]
    \centering
    \includegraphics[width=\columnwidth]{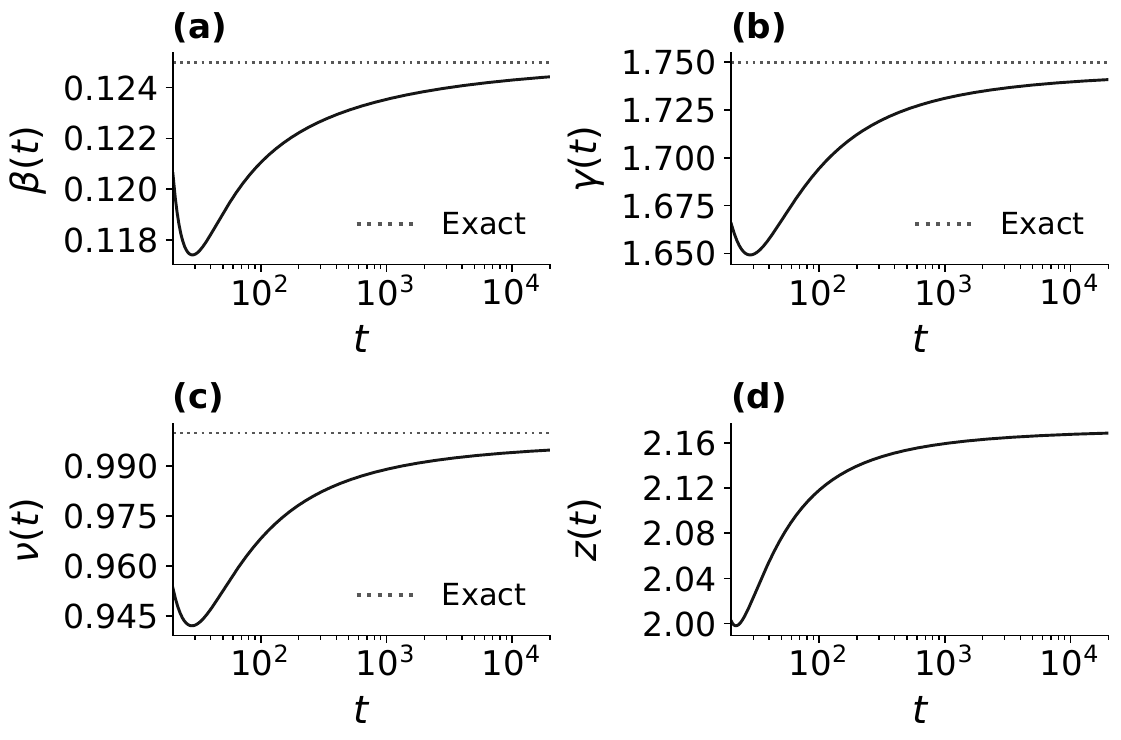}
    \caption{Time dependence of the critical exponents obtained by GPR for the 2D Ising model. Panels (a)--(d) show $\beta(t)$, $\gamma(t)$, $\nu(t)$, and $z(t)$, respectively. The solid lines show the results obtained from the logarithmic derivatives of the GPR fits, and the horizontal dotted lines indicate the exact values of the static critical exponents. The data used in the regression cover the interval $20\leq t\leq2\times10^4$.}
    \label{fig:ising_exponent_time}
\end{figure}

We first used GPR to examine how the choice of evaluation times for the Shanks transformation affects the extrapolated critical exponents.
For each observable, we selected 100 logarithmically spaced times in the analysis interval and added the point $(X_i,Y_{i,q},E_{i,q})=(0,0,0)$ to the data for GPR.
Figure~\ref{fig:ising_regression} shows the regression results.
We calculated the local exponents from the logarithmic derivatives of the GPR fits and substituted them into Eq.~(\ref{eq:critical_exponents_from_local_exponents}) to obtain $\beta(t)$, $\gamma(t)$, $\nu(t)$, and $z(t)$.
Figure~\ref{fig:ising_exponent_time} shows their time dependence.

\begin{figure}[htbp]
    \centering
    \includegraphics[width=\columnwidth]{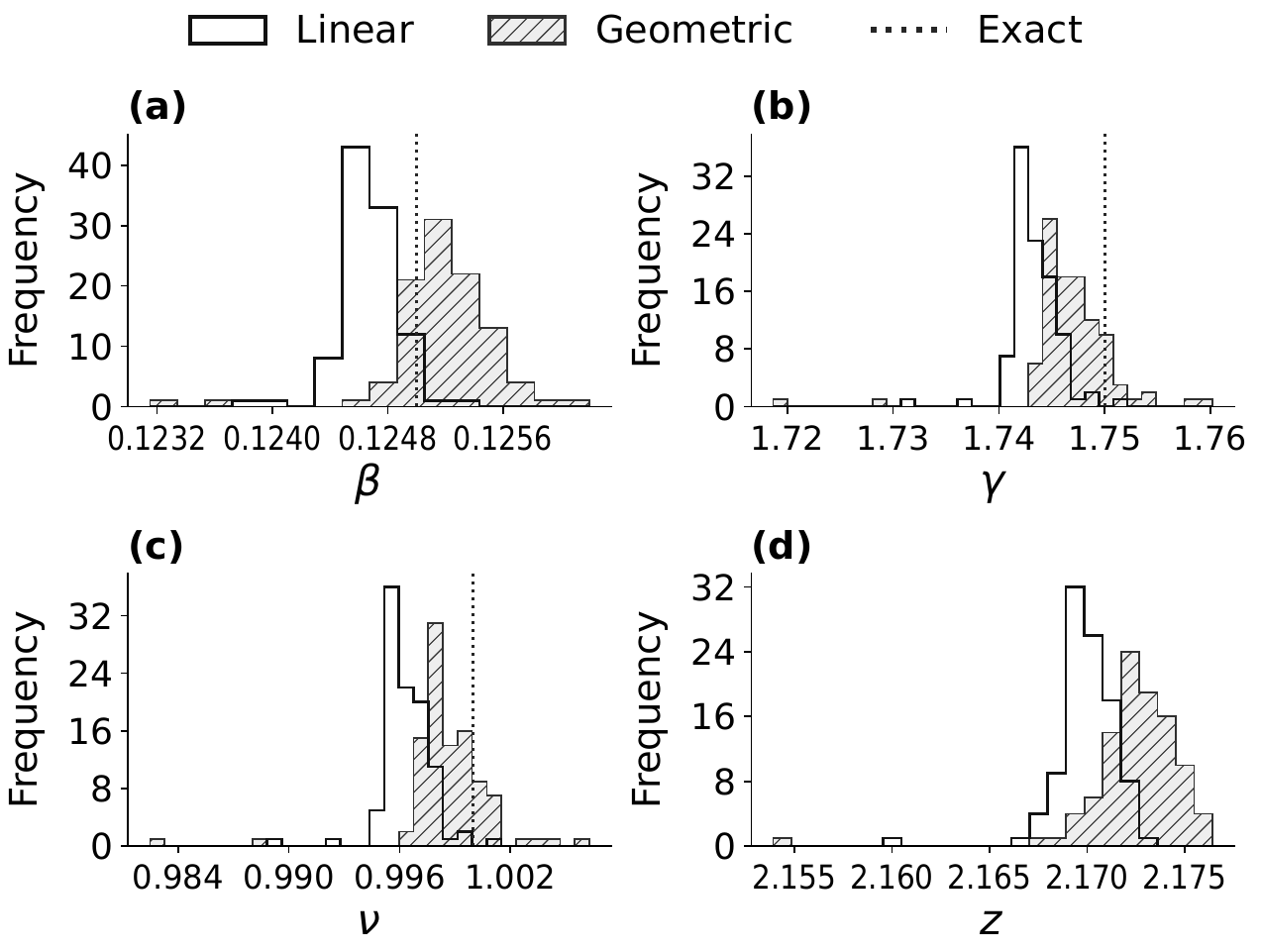}
    \caption{Bootstrap distributions of the extrapolated critical exponents for the 2D Ising model. Panels (a)--(d) show $\beta$, $\gamma$, $\nu$, and $z$, respectively. The open histograms correspond to linearly spaced times (Linear) and the hatched histograms to geometrically spaced times (Geometric). The dotted lines indicate the exact values of the static critical exponents.}
    \label{fig:ising_extrapolation}
\end{figure}

For extrapolation, we evaluated each critical exponent at the 1003 geometrically spaced times and at the 1003 linearly spaced times defined in Eq.~(\ref{eq:sequence_for_extrapolation}).
Figure~\ref{fig:ising_extrapolation} shows the distributions of the extrapolated values obtained from the bootstrap samples.
Table~\ref{tab:ising_exponents} lists the extrapolated values for the original sample and the standard deviations obtained from 100 bootstrap samples.
With geometrically spaced times, the estimates of $\beta$, $\gamma$, and $\nu$ all agree with the exact values within statistical errors.
With linearly spaced times, deviations from the exact values remain for all three static critical exponents.
These results show that extrapolation is more effective for the sequences constructed using geometrically spaced times.

\begin{table}[htbp]
    \centering
    \caption{Critical exponents of the 2D Ising model obtained by extrapolating the sequences of finite-time estimates from GPR. The numbers in parentheses are the bootstrap standard deviations in the last digits.}
    \label{tab:ising_exponents}
    \setlength{\tabcolsep}{3pt}
    \begin{tabular}{@{}lrrrr@{}}
        \hline
        Time sequence & $\beta$ & $\gamma$ & $\nu$ & $z$ \\
        \hline
        Linearly spaced & 0.1246(2) & 1.742(2) & 0.996(1) & 2.170(2) \\
        Geometrically spaced & 0.1251(4) & 1.746(4) & 0.998(3) & 2.173(3) \\
        Exact values & $0.125$ & $1.75$ & $1$ & --- \\
        \hline
    \end{tabular}
\end{table}

\begin{figure}[htbp]
    \centering
    \includegraphics[width=\columnwidth]{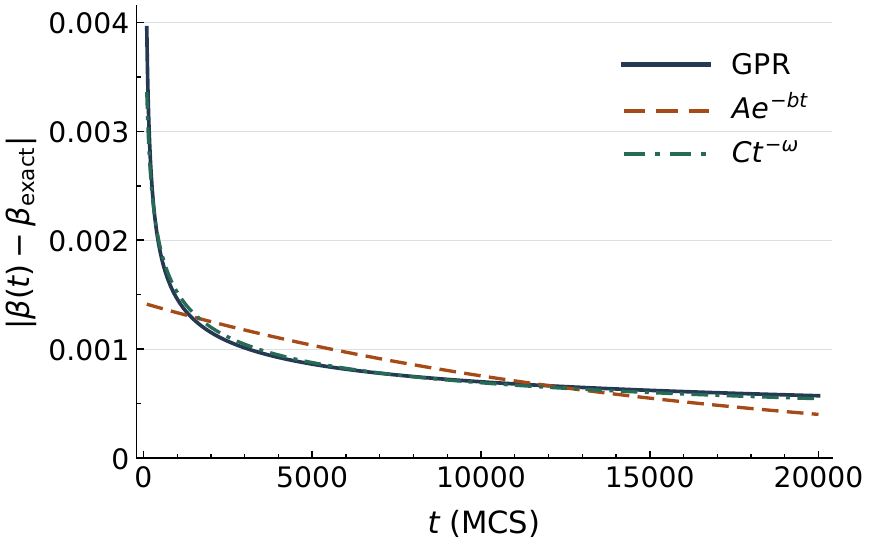}
    \caption{(Color online) Time dependence of $|\beta(t)-\beta_{\mathrm{exact}}|$ for the 2D Ising model. The solid line shows the GPR result. The dashed and dash-dotted lines show the exponential fit $Ae^{-bt}$ and the power-law fit $Ct^{-\omega}$, respectively. The fitted parameters are $A=1.42\times10^{-3}$, $b=6.33\times10^{-5}$, $C=1.63\times10^{-2}$, and $\omega=0.34$.}
    \label{fig:ising_beta_error}
\end{figure}

To examine the functional form of the finite-time correction, we studied the time dependence of $|\beta(t)-\beta_{\mathrm{exact}}|$ as in Ref.~\citen{Osada2024}.
Figure~\ref{fig:ising_beta_error} shows the absolute difference between $\beta(t)$ obtained from the GPR fits and the exact value $\beta_{\mathrm{exact}}=1/8$.
We also show fits to an exponential function $Ae^{-bt}$ and a power law $Ct^{-\omega}$.
Both fits were obtained by least squares with equal weights at all integer times in the interval $100\leq t\leq 2\times10^4$ MCSs.
The root-mean-square residual was $2.10\times10^{-4}$ for the exponential fit and $3.43\times10^{-5}$ for the power-law fit.
The smaller residual for the power law supports the assumption that the finite-time correction decays as a power of time and suggests that geometrically spaced times are appropriate for the Shanks transformation.

We next present the results obtained with the RBF network described in Sect.~\ref{sec:rbf_regression}.
To limit the computational cost, we used data at only 100 times for GPR.
For NN regression, we used the relaxation data for $1/m$, $\chi$, and $\partial m$ at all $19\,981$ integer times in the same interval, $20\leq t\leq 2\times10^4$ MCSs, including the times omitted in GPR.

We used fivefold cross-validation to select the number of hidden units $H$ common to the three observables from the candidates $H=1,\ldots,20$.
For each fold, we used the weighted MSE averaged over the three observables as the validation loss.
The mean validation loss was smallest at $H=5$.
Adding one standard error to this minimum gave a threshold of $0.902358$.
Table~\ref{tab:ising_nn_validation} lists the results in increasing order of mean validation loss up to and including $H=11$, the first entry above the threshold.
Following the one-standard-error rule, we selected $H=4$, the smallest number of units for which the mean validation loss did not exceed the threshold.

\begin{table}[htbp]
    \centering
    \caption{The eight lowest mean validation losses for the NN in the 2D Ising model, in increasing order. Here, $H$ is the number of hidden units, and $\overline L(H)$ and $\sigma_L(H)$ are the mean and standard deviation of the validation loss in fivefold cross-validation, respectively. The minimum at $H=5$ gives the threshold $\overline L(5)+\sigma_L(5)/\sqrt{5}\simeq 0.902358$ under the one-standard-error rule. We selected $H=4$, the smallest number of units with a mean validation loss at or below this threshold.}
    \label{tab:ising_nn_validation}
    \begin{tabular}{rcc}
        \hline
        $H$ & $\overline L(H)$ & $\sigma_L(H)$ \\
        \hline
        5 & 0.789209 & 0.253009 \\
        6 & 0.793063 & 0.244330 \\
        7 & 0.796753 & 0.240784 \\
        8 & 0.807524 & 0.234016 \\
        9 & 0.816014 & 0.225426 \\
        4 & 0.847987 & 0.289066 \\
        10 & 0.892354 & 0.241060 \\
        11 & 1.231929 & 0.156995 \\
        \hline
    \end{tabular}
\end{table}

With $H$ fixed at 4, we fitted the original dataset and each bootstrap sample.
We obtained the local exponents from the logarithmic derivatives of the regression functions, evaluated $\beta(t)$, $\gamma(t)$, $\nu(t)$, and $z(t)$ at 1003 geometrically spaced times in the analysis interval, and extrapolated the resulting sequences.
Table~\ref{tab:ising_nn_exponents} gives the extrapolated values for the original sample and the standard deviations of the 100 bootstrap estimates.
For all three static critical exponents, the statistical errors were smaller for the NN than for GPR.

\begin{table}[htbp]
    \centering
    \caption{Critical exponents of the 2D Ising model estimated using geometrically spaced times.}
    \label{tab:ising_nn_exponents}
    \begin{tabular}{lrrrr}
        \hline
        Method & $\beta$ & $\gamma$ & $\nu$ & $z$ \\
        \hline
        NN & 0.1252(2) & 1.751(1) & 1.0007(8) & 2.176(4) \\
        GPR & 0.1251(4) & 1.746(4) & 0.998(3) & 2.173(3) \\
        Exact & $0.125$ & $1.75$ & $1$ & --- \\
        \hline
    \end{tabular}
\end{table}

Table~\ref{tab:ising_z_comparison} compares our estimate of the dynamic critical exponent $z$ with previous estimates.
Various methods have been used to estimate $z$ for the 2D Ising model, and the reported values show some scatter.
Using the NN and geometrically spaced times, we obtained $z=2.176(4)$.

\begin{table}[htbp]
    \centering
    \caption{Comparison of estimates of the dynamic critical exponent $z$ for the 2D Ising model.}
    \label{tab:ising_z_comparison}
    \small
    \begin{tabular}{@{}lr@{}}
        \hline
        Reference & $z$ \\
        \hline
        Ito (1993)\cite{Ito1993} & 2.165(10) \\
        Linke et al. (1995)\cite{Linke1995} & 2.160(5) \\
        Li et al. (1996)\cite{Li1996} & 2.143(5) \\
        Nightingale and Bl\"ote (1996)\cite{Nightingale1996} & 2.1665(12) \\
        Okano et al. (1997)\cite{Okano1997} & 2.137(11) \\
        Wang and Gan (1998)\cite{Wang1998} & 2.169(3) \\
        Nightingale and Bl\"ote (2000)\cite{Nightingale2000} & 2.1667(5) \\
        Liu et al. (2014)\cite{Liu2014} & 2.1767(5) \\
        Adzhemyan et al. (2022)\cite{Adzhemyan2022} & 2.14(2) \\
        Bisson et al. (2025)\cite{Bisson2025} & 2.1676(1) \\
        Our result & 2.176(4) \\
        \hline
    \end{tabular}
\end{table}

\subsection{\raggedright 2D Ashkin--Teller model at the Fateev--Zamolodchikov point}
\label{sec:at_fz_results}
We next consider the symmetric Ashkin--Teller model on a square lattice and apply our method at the Fateev--Zamolodchikov point.\cite{Fateev1982}
The Hamiltonian is given by
\begin{equation}
    \label{eq:at_fz_hamiltonian}
    \begin{gathered}
    H=-\sum_{\langle i,j\rangle}
    \left[J_2(\sigma_i\sigma_j+\tau_i\tau_j)
    +J_4\sigma_i\tau_i\sigma_j\tau_j\right],
    \\ \sigma_i,\tau_i\in\{-1,+1\},
    \end{gathered}
\end{equation}
where the sum runs over nearest-neighbor pairs of sites and $J_2>0$.
We measure temperature in units of $J_2/k_{\mathrm B}$.
In our convention, the coupling ratio and the exact critical temperature at the Fateev--Zamolodchikov point are given by\cite{Picco2010}
\begin{equation}
    \label{eq:at_fz_critical_point}
    \begin{aligned}
    \frac{J_4}{J_2}
    &=\frac{\log(1+\sqrt{2})}
           {2\log\left(\sqrt[4]{2}+\sqrt{\sqrt{2}-1}\right)},
    \\
    T_{\mathrm c}
    &=\frac{2}{\log\left(\sqrt[4]{2}+\sqrt{\sqrt{2}-1}\right)}.
    \end{aligned}
\end{equation}
As the order parameter, we use the polarization
\begin{equation}
    \label{eq:at_fz_polarization}
    p(t)=\frac{1}{N}\sum_i\sigma_i(t)\tau_i(t).
\end{equation}
We replace $m$ by $p$ in the analysis of Sect.~\ref{sec:fluctuation_relaxation_analysis} and consider the polarization fluctuation $\chi_p$ and the absolute value $\partial p$ of the covariance between the polarization and the energy.
We use the energy per site in units of $J_2$ and keep $J_4/J_2$ fixed.
The correlation length exponent at the Fateev--Zamolodchikov point is $\nu=3/4$.\cite{Lottini2010}
The known relation for the scaling dimension of the polarization\cite{Delfino2004} and the usual scaling relations give $\beta=1/8$ and $\gamma=5/4$ for the polarization.

We performed Metropolis simulations at the exact critical temperature $T_{\mathrm c}$, starting from the state with $\sigma_i=\tau_i=+1$ at every site.
We imposed skewed periodic boundary conditions on a lattice of $N=L(L-1)$ sites.
One MCS consists of updating each of the $\sigma$ and $\tau$ spins once at every site.

\begin{figure}[!htbp]
    \centering
    \includegraphics[width=\columnwidth]{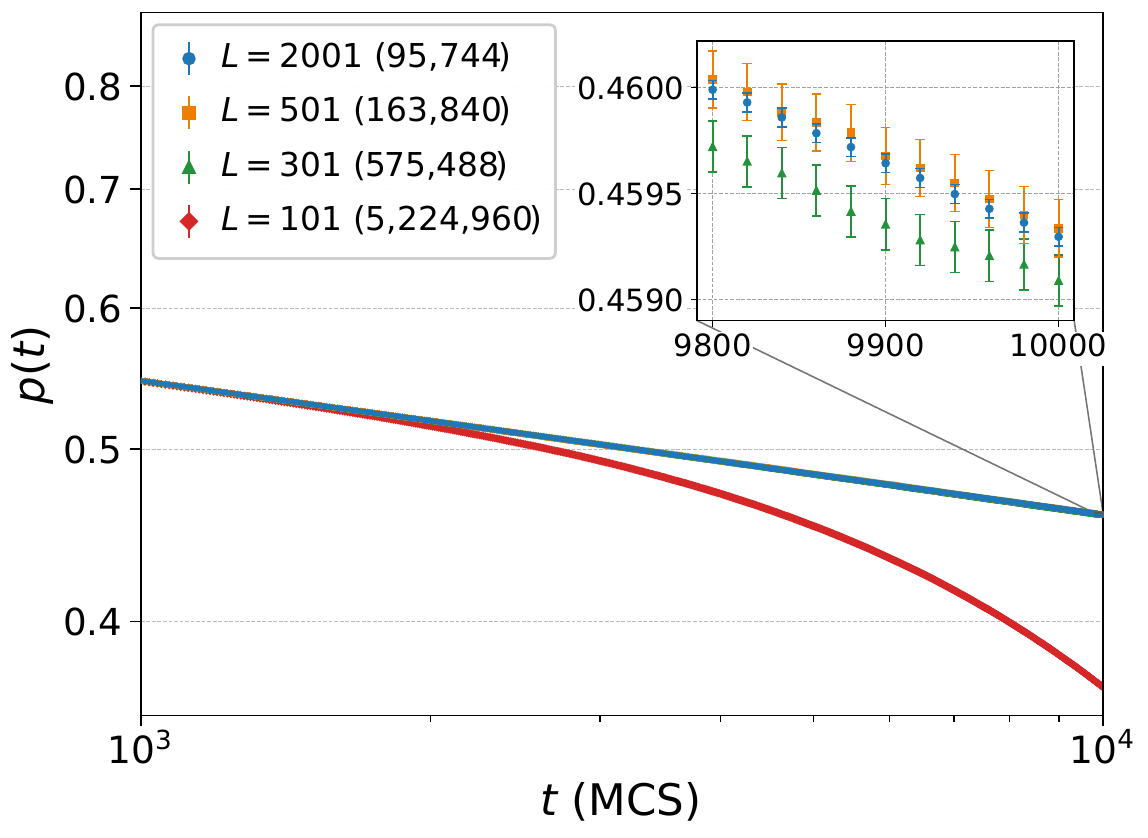}
    \caption{(Color online) Size dependence of $p(t)$ for the Ashkin--Teller model at the Fateev--Zamolodchikov point. The main panel shows the data at intervals of 10 MCSs, and the inset shows the last 200 MCSs at intervals of 20 MCSs. The sample sizes are given in parentheses in the legend.}
    \label{fig:at_fz_size_dependence}
\end{figure}

Figure~\ref{fig:at_fz_size_dependence} shows the size dependence of the relaxation of the polarization.
The relaxation curves for $L=501$ and $L=2001$ almost coincide, and the two curves agree within statistical errors even in the enlarged view of the late stages of relaxation.
We therefore consider finite-size effects to be negligible up to $10^4$ MCSs for $L=501$.

For the final estimates of the critical exponents, we used a lattice with $L=501$ and $N=250\,500$ and averaged the relaxation data up to $10^4$ MCSs over $10\,874\,880$ samples.
The starting times determined by excluding the initial relaxation were 24, 42, and 31 MCSs for $p$, $\chi_p$, and $\partial p$, respectively.
Taking the largest of these values, we chose $42\leq t\leq10^4$ MCSs as the common analysis interval.

As in Sect.~\ref{sec:ising_results}, we first used GPR to examine how the choice of evaluation times affects the extrapolated values.
For each of $1/p$, $\chi_p$, and $\partial p$, we performed GPR using data at 100 logarithmically spaced times in the analysis interval and the additional point $(X_i,Y_{i,q},E_{i,q})=(0,0,0)$.
We substituted the local exponents obtained from the logarithmic derivatives of the regression functions into Eq.~(\ref{eq:critical_exponents_from_local_exponents}).
We then evaluated $\beta(t)$, $\gamma(t)$, $\nu(t)$, and $z(t)$ at 1003 geometrically spaced times and at 1003 linearly spaced times and extrapolated each sequence.

Table~\ref{tab:at_fz_exponents} lists the extrapolated values for the original sample and the standard deviations obtained from 100 bootstrap samples.
With geometrically spaced times, the estimates of $\beta$, $\gamma$, and $\nu$ all agree with the exact values within statistical errors.
Although linearly spaced times yield smaller statistical errors for all three static critical exponents, the deviation of each estimate from the exact value exceeds its statistical error.
For the relaxation of the polarization, as for that of the magnetization, geometric spacing reduces the deviations of all three static critical exponents from their exact values.

\begin{table}[htbp]
    \centering
    \caption{Critical exponents of the Ashkin--Teller model at the Fateev--Zamolodchikov point obtained by extrapolating the GPR results.}
    \label{tab:at_fz_exponents}
    \setlength{\tabcolsep}{3pt}
    \begin{tabular}{@{}lrrrr@{}}
        \hline
        Time sequence & $\beta$ & $\gamma$ & $\nu$ & $z$ \\
        \hline
        Linearly spaced & 0.1237(2) & 1.258(1) & 0.7525(8) & 2.148(2) \\
        Geometrically spaced & 0.1255(6) & 1.249(3) & 0.750(2) & 2.146(5) \\
        Exact values & $0.125$ & $1.25$ & $0.75$ & --- \\
        \hline
    \end{tabular}
\end{table}

We next used an RBF network to fit the relaxation data for $1/p$, $\chi_p$, and $\partial p$ at all $9\,959$ integer times in the same analysis interval.
To select the number of units $H$ common to the three observables, we performed fivefold cross-validation for $H=1,\ldots,20$.
The mean validation loss was smallest at $H=7$, and adding one standard error to this minimum gave a threshold of $0.978675$.
Table~\ref{tab:at_fz_nn_validation} lists the results in increasing order of mean validation loss up to and including $H=12$, the first entry above the threshold.
Following the one-standard-error rule, we selected $H=5$, the smallest number of units for which the mean validation loss did not exceed the threshold.

\begin{table}[htbp]
    \centering
    \caption{The eight lowest mean validation losses for the NN in the 2D Ashkin--Teller model at the Fateev--Zamolodchikov point, in increasing order. Here, $H$ is the number of hidden units, and $\overline L(H)$ and $\sigma_L(H)$ are the mean and standard deviation of the validation loss in fivefold cross-validation, respectively. The minimum at $H=7$ gives the threshold $\overline L(7)+\sigma_L(7)/\sqrt{5}\simeq 0.978675$ under the one-standard-error rule. We selected $H=5$, the smallest number of units with a mean validation loss at or below this threshold.}
    \label{tab:at_fz_nn_validation}
    \begin{tabular}{rcc}
        \hline
        $H$ & $\overline L(H)$ & $\sigma_L(H)$ \\
        \hline
        7 & 0.883300 & 0.213265 \\
        6 & 0.884720 & 0.232572 \\
        8 & 0.890680 & 0.221053 \\
        9 & 0.895382 & 0.227022 \\
        10 & 0.899060 & 0.236465 \\
        11 & 0.915339 & 0.250242 \\
        5 & 0.973977 & 0.270808 \\
        12 & 1.107734 & 0.229788 \\
        \hline
    \end{tabular}
\end{table}

With $H$ fixed at 5, we fitted the original sample and each of the 100 bootstrap samples.
We extrapolated the sequences of $\beta(t)$, $\gamma(t)$, $\nu(t)$, and $z(t)$ evaluated at 1003 geometrically spaced times.
Table~\ref{tab:at_fz_nn_exponents} compares the extrapolated values obtained by NN regression and GPR.
The NN estimates of all three static critical exponents agree with the exact values within statistical errors.
As in the Ising model, the NN yields smaller statistical errors than GPR for all three exponents.

\begin{table}[htbp]
    \centering
    \caption{Critical exponents of the Ashkin--Teller model at the Fateev--Zamolodchikov point extrapolated using geometrically spaced times. The numbers in parentheses are the bootstrap standard deviations in the last digits.}
    \label{tab:at_fz_nn_exponents}
    \begin{tabular}{lrrrr}
        \hline
        Method & $\beta$ & $\gamma$ & $\nu$ & $z$ \\
        \hline
        NN & 0.1248(4) & 1.252(2) & 0.751(1) & 2.149(4) \\
        GPR & 0.1255(6) & 1.249(3) & 0.750(2) & 2.146(5) \\
        Exact & $0.125$ & $1.25$ & $0.75$ & --- \\
        \hline
    \end{tabular}
\end{table}

\section{Summary and Discussion}
\label{sec:summary}
We investigated how the choice of evaluation times for extrapolation and the method of fitting the relaxation data affect estimates of critical exponents for the 2D Ising model and the 2D Ashkin--Teller model at the Fateev--Zamolodchikov point.
We applied the Shanks transformation to sequences of critical exponents obtained from the GPR fits.
With linearly spaced evaluation times, deviations from the exact values remained for all three static critical exponents in both models.
With geometrically spaced times, the estimates of $\beta$, $\gamma$, and $\nu$ agreed with the exact values within statistical errors for both models.

If the finite-time correction is proportional to $t^{-\omega}$, the correction evaluated at geometrically spaced times decays exponentially with the sequence index.
For the Ising model, a power law gave a better fit than an exponential function to the absolute difference between $\beta(t)$ and its exact value.
This result supports the use of geometrically spaced times.
Although we focused on the NER method, extrapolation using geometrically spaced system sizes may likewise be effective in finite-size scaling analysis when the corrections decay as a power of the system size.
Testing this possibility is a subject for future study.

The statistical errors of the static critical exponents of the Ising model obtained by GPR with geometrically spaced times are larger than those reported in Ref.~\citen{Osada2024}.
A direct comparison of the statistical errors is difficult, however, because the two studies differ in the construction of the sequences for extrapolation, the number of samples, the procedure for excluding the initial relaxation, and the unit of bootstrap resampling.

To make full use of the large datasets obtained in NER simulations, we also fitted the relaxation data with an NN.
The computational cost of GPR restricted the regression to data at 100 times, whereas the NN enabled us to use the data at every integer time in the analysis interval.
When we used the same geometrically spaced times for extrapolation, the NN yielded smaller statistical errors than GPR for all three static critical exponents with known exact values in both models.
These results suggest that, as in dynamical scaling analysis,\cite{Terasawa2026} the use of an NN to analyze large datasets can improve the precision of critical exponent estimates from the relaxation of fluctuations.
In both models, geometric spacing reduced deviations from the exact values of the static critical exponents, while NN regression using the full dataset reduced statistical errors.

\section*{Acknowledgments}
This work was supported by JST SPRING, Grant Number JPMJSP2131. The authors would like to thank Shogo Nishimoto for valuable comments and for providing helpful information. The authors are also grateful to the Supercomputer Center at the Institute for Solid State Physics, University of Tokyo, for the use of their facilities.

\end{document}